\documentclass[aps,preprint,preprintnumbers,amsmath,amssymb]{revtex4}
\usepackage{amsmath,mathrsfs,amsbsy,color,graphicx,bm,amsthm,amsfonts}
\usepackage{units}
\usepackage{natbib}
\usepackage{bbm}
\usepackage{graphicx}
\usepackage{times}
\usepackage{dcolumn}
\usepackage{mathrsfs}
\usepackage{amsmath,amssymb,epsfig}
\usepackage{epstopdf}
\usepackage{hyperref}

\begin{document}

\title{Coherence-assisted discrimination of Hartle–Hawking and Unruh vacua with two detectors}

\author{Qianqian Liu$^{1}$\footnote{Email: qianqianliu@xtu.edu.cn}, Cuihong Wen$^{2}$, and Jieci Wang$^{3}$\footnote{Email: jcwang@hunnu.edu.cn (corresponding author)}}
\affiliation{$^1$  Department of Physics, Xiangtan University, Xiangtan 411105, Hunan Province, China }
  \affiliation{$^2$ College of Information Science and Engineering, Hunan Normal University, Changsha 410081, Hunan, China}
   \affiliation{$^3$  Department of Physics and Collaborative Innovation Center for Quantum Effects and Applications, Hunan Research Center of the Basic Discipline for Quantum Effects and Quantum Technologies, Hunan Normal University, Changsha 410081, China}

\begin{abstract}

We examine how the Hartle–Hawking and Unruh vacua can be distinguished using spatially separated static Unruh–DeWitt detectors derivatively coupled to a massless scalar field in $(1+1)$-dimensional Schwarzschild spacetime.
Using the difference in the derivative Wightman functions of the two vacua, we derive leading order analytical expressions for the error probabilities of three discrimination strategies: single-detector discrimination, two-detector local energy basis measurement, and two-detector global Helstrom measurement.
At leading order, only the coherence difference between the joint ground and doubly excited states contributes to the additional advantage of global Helstrom measurements over local energy-basis measurements.
For the parameters considered, the coherence-assisted gain exhibits a nonmonotonic radial dependence, reaching a maximum at a finite distance from the event horizon. Reducing the detector separation or energy gap enhances this gain, while lower energy gaps also extend its appreciable radial range. Our results establish a quantitative relation between vacuum induced differences in detector state coherences and operational vacuum distinguishability in curved spacetime.

\end{abstract}
\vspace*{0.5cm}

\maketitle
\section{Introduction}\label{section1} 

In quantum field theory in curved spacetime, the definition of a vacuum state depends on the choice of positive frequency field modes \cite{UM0,nu1,Hu_2012,information2,Ivette}. In Schwarzschild spacetime, the Hartle–Hawking (HH) vacuum describes a black hole in thermal equilibrium with a radiation bath, whereas the Unruh (U) vacuum describes outgoing Hawking radiation in the absence of incoming particles from past null infinity \cite{PRD2188,UM1}. For a given black hole mass, both vacua are associated with the same Hawking temperature \cite{gibbons1977,Hawking,Hawking2,PhysRevD065015,wuDoes2023a}, but differ in their field correlation functions. Their distinguishability therefore depends on how these field correlations are sampled by physical probes.

To leading order in the coupling strength, the excitation probability of an Unruh–DeWitt (UDW) detector is determined by the Wightman function evaluated along its worldline \cite{UM1,Louko_2008,PhysRevD104002,RevModPhys787,Hu_2012,PhysRevD025001,JA2014,2018Harvesting1,liDoes2025a}. For two spatially separated detectors interacting with the same quantum field, the joint reduced state additionally depends on the field correlations between their respective worldlines \cite{JA2014,2018Harvesting1}. The generation of correlations between initially uncorrelated detectors through local detector–field interactions has been studied in the context of entanglement harvesting \cite{PhysRevD.92.064042,reznik03,PhysRevD.98.125005,congEff20,PhysRevD.105.085012,PhysRevD.111.104052,Henderson2018,liuHarvestingCorrelationsBTZ2025a}. Differences between the HH and U vacua may therefore be reflected not only in the individual excitation probabilities but also in the coherences of the joint detector state.

In quantum hypothesis testing, the discrimination of the HH and U vacua can be formulated as a binary discrimination problem between the corresponding reduced detector states \cite{asp2010a,WOS0014,Z2,liuopt24}. The Helstrom bound determines the minimum error probability achievable through unrestricted quantum measurements \cite{QIB1,Helstrom,QIXu}. Local energy-basis measurements access differences in the detector population distributions, whereas unrestricted joint measurements can also exploit differences in the off-diagonal elements of the joint density matrices \cite{piranQuantum2019,harney2021,harneyAnalytical2021,wuHarvesting2025a}. Motivated by the operational role of quantum coherence in discrimination tasks \cite{PhysRevLett.116.150502,PhysRevX.9.031053,PhysRevD.109.025007}, we investigate which vacuum-dependent detector coherence differences contribute to vacuum discrimination and how their contributions depend on the detector configuration and interaction parameters.

In this work, we investigate the discrimination of the HH and U vacua in $(1+1)$-dimensional Schwarzschild spacetime using derivative coupled UDW detectors. To second order in the detector–field coupling, we derive analytical expressions for the discrimination error probabilities directly from the difference in the derivative Wightman functions. We compare single-detector discrimination (SD), two-detector discrimination with local energy-basis measurements (TDL), and two-detector discrimination with optimal global measurements (TDG), thereby separating the improvement due to the addition of a second detector from the coherence-assisted gain of joint measurements. We find that the latter arises from the coherence difference between the joint ground and doubly excited states, while the coherence difference within the single excitation subspace does not contribute to this gain.
We further establish an analytical upper bound on the coherence-assisted gain from the nonnegative spectral structure of the vacuum correlation difference.
We examine the radial dependence of vacuum distinguishability and show that, within the parameter ranges considered, the coherence-assisted gain exhibits a nonmonotonic radial dependence and is enhanced by reducing either the proper detector separation or the detector energy gaps.

This paper is structured as follows. In Sec. II, we introduce the quantum field and derivative coupled detector in $(1+1)$-dimensional Schwarzschild spacetime. In Sec. III, we derive analytical expressions for the discrimination error probabilities of the SD, TDL, and TDG strategies. In Sec. IV, we analyze the discrimination advantage and coherence-assisted gain for different detector configurations and parameters. Finally, we summarize and discuss our results in Sec. V.

\section{Quantum field and detector model in Schwarzschild spacetime}\label{section2}
We consider a massless scalar field propagating in the exterior region of a $(1+1)$-dimensional Schwarzschild spacetime within the fixed background approximation. The spacetime metric is given by \cite{2020Harvesting,PhysRevD025001,2018Harvesting1}
\begin{equation}
ds^2=-f(r)dt^2+\frac{dr^2}{f(r)},
\qquad
f(r)=1-\frac{2M}{r},
\end{equation}
where \(M\) denotes the black hole mass and the event horizon is located at \(r_h=2M\). The surface gravity and Hawking temperature are given by \(\kappa=1/(4M)\) and \(T_H=\kappa/(2\pi)=1/(8\pi M)\).
Throughout this work, we adopt natural units (\(G=\hbar=k_B=1\)).

Introducing the tortoise coordinate $r_*$, the outgoing and ingoing null coordinates are defined as
\begin{equation}
u=t-r_*, \quad v=t+r_*,  \quad r_*=r+2M\ln\left(\frac{r}{2M}-1\right).
\end{equation}
The massless Klein–Gordon equation \(\Box\hat\phi=0\) then reduces to the conformally flat form \cite{UM0}
\begin{equation}
\partial_u\partial_v\hat\phi=0,
\end{equation}
which allows the scalar field to be decomposed into independent outgoing and ingoing sectors. In the exterior region, the corresponding positive frequency Schwarzschild modes can be written as
\begin{equation}
u_\nu^{\mathrm{out}}=
\frac{e^{-i\nu u}}{\sqrt{4\pi\nu}},
\qquad
u_\nu^{\mathrm{in}}=
\frac{e^{-i\nu v}}{\sqrt{4\pi\nu}},
\end{equation}
where \(\nu>0\) is the Killing frequency.

The HH and U vacua differ in the mode occupation numbers of the two sectors. The HH state describes thermal equilibrium, with both outgoing and ingoing modes thermally populated at the Hawking temperature. However, the Unruh state describes an outgoing thermal sector together with an ingoing sector that is in the Schwarzschild vacuum. Thus, when restricted to the exterior region, the two states have identical outgoing mode contributions to their two-point functions, while their ingoing mode occupation numbers differ by \cite{Hawking,PRD2188}
\begin{equation}
n_H(\nu)=\frac{1}{e^{8\pi M\nu}-1},
\qquad h(\nu)=\nu n_H(\nu).
\end{equation}
To probe the quantum field, we employ the derivative coupled UDW detector, which is particularly suitable for massless scalar fields in $(1+1)$-dimensional spacetime. 
We define the derivative Wightman function with respect to the Schwarzschild Killing time as \cite{PhysRevD025001}
\begin{equation}
\mathcal W_j(x,x') = \langle 0_j|\partial_t\hat{\phi}(x)
\partial_{t'}\hat{\phi}(x')|0_j\rangle,
\quad j\in\{\mathrm{HH},\mathrm{U}\},
\end{equation}
The difference between the HH and U derivative Wightman functions originates entirely from the additional thermal population of the ingoing sector. Using the normalized ingoing Schwarzschild modes, one obtains
\begin{equation}
\Delta\mathcal W(x,x')
\equiv\mathcal W_{\mathrm{HH}}(x,x')
-\mathcal W_{\mathrm U}(x,x')
=
\frac1{2\pi}\int_0^\infty d\nu\,
h(\nu)
\cos[\nu(v-v')].
\end{equation}

\begin{figure}[htbp]
\centering
\includegraphics[width=0.6\textwidth]{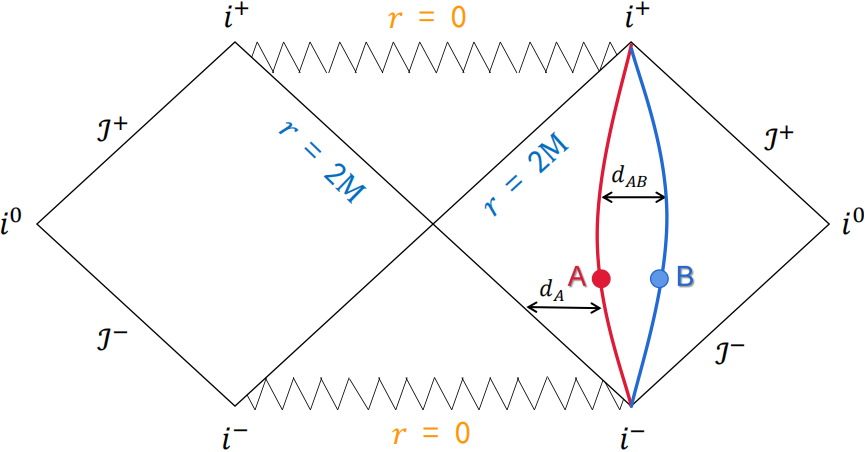}
\caption{ Penrose diagram of the maximally extended Schwarzschild spacetime, showing two static Unruh–DeWitt detectors A and B located in the right exterior region, with \(2M<r_A<r_B\). The detectors follow fixed radius worldlines, and their proper radial distances from the event horizon and from each other are denoted by \(d_A\) and \(d_{AB}\), respectively. The diagonal boundaries represent the event horizons (\(r=2M\)), while the wavy boundaries correspond to the curvature singularities (\(r=0\)).}
\label{penrose}
\end{figure}

We consider two static detectors, labeled A and B, located at fixed radial positions $2M<r_A<r_B$, as illustrated in Fig. \ref{penrose}. Their worldlines are parametrized by $x_\mu(t)=(t,r_\mu)$, with $\mu\in\{A,B\}$. To characterize the detector configuration geometrically, we introduce the proper radial distance from the event horizon along a constant Schwarzschild time hypersurface,
\begin{equation}
d_\mu=\int_{2M}^{r_\mu}\frac{dr'}{\sqrt{f(r')}}.
\end{equation}
Their proper radial separation is therefore given by $d_{AB}=d_B-d_A$.
These proper distances characterize the spatial configuration of the detectors, whereas the tortoise coordinate difference determines the spatial dependence of the ingoing field correlations. In particular, the ingoing null coordinate difference between the two detector worldlines is \cite{2020Harvesting}
\begin{equation}
v_A(t)-v_B(t')
=t-t'+\Delta r_*.
\end{equation}
Consequently,
\begin{equation}
\Delta\mathcal W_{AB}(t,t')
=D\!\left(t-t'+\Delta r_*\right),
\end{equation}
where
\begin{equation}
D(z)=\frac1{2\pi}\int_0^\infty d\nu\,
h(\nu)\cos(\nu z), \qquad \Delta r_*=r_{*A}-r_{*B}.
\end{equation}
The kernel \(D(z)\) is real, even, and remains finite in the coincidence limit.
The present analysis is restricted to a $(1+1)$-dimensional conformal scalar field model. Angular modes, greybody scattering, backreaction, and higher-order detector-field interactions are not included. This setting allows the vacuum-dependent detector responses to be expressed through convergent one-dimensional spectral integrals and permits an analytical comparison of local and joint discrimination measurements.

\section{Detector-based discrimination of black hole vacua
}\label{section3}

\subsection{Single-Detector Discrimination
}\label{section31}

We first consider a static UDW detector interacting with a massless scalar field outside a Schwarzschild black hole. The detector is modeled as a two-level system with ground state \(|g\rangle\), excited state \(|e\rangle\), and proper energy gap \(\Omega\). 
The detector proper time satisfies \(d \tau=\sqrt{f(r)}dt\), 
and the corresponding energy gap with respect to Schwarzschild Killing time is \(\omega=\Omega\sqrt{f(r)}\).
The interaction picture Hamiltonian for the derivative coupling is given by \cite{PhysRevD025001,tang2026}
\begin{equation}
\hat{H}_I(t)=\lambda\chi(t)
\left(e^{i\omega t}\hat{\sigma}^+ +e^{-i\omega t}\hat{\sigma}^-\right)
\partial_t\hat{\phi}(t,r),
\end{equation}
where \(\lambda\) denotes the effective coupling strength and \(\chi(t)=\exp[-t^2/(2\sigma^2)]\) is a Gaussian switching function of coordinate time width \(\sigma\) \cite{Louko_2008,PhysRevD.104.125005}.
The interaction-picture evolution operator is given by
\begin{equation}
\hat{U}=\mathcal{T}\exp\left[-i\int_{-\infty}^{\infty}dt\,\hat{H}_I(t)\right],
\end{equation}
where $\mathcal{T}$ denotes the time-ordering operator. In the weak-coupling regime, the Dyson expansion up to second order in the coupling strength yields
\begin{align}
\hat{U}={}&\mathbb{I}-i\int_{-\infty}^{\infty}dt\,\hat{H}_I(t)-\int_{-\infty}^{\infty}dt\int_{-\infty}^{t}dt'\,
\hat{H}_I(t)\hat{H}_I(t')+\mathcal{O}(\lambda^3).
\end{align}
For a detector initially in its ground state, the reduced density matrix to second order in the coupling strength reads
\begin{equation}
\rho_D^{(j)}=
\begin{pmatrix}
1-\mathcal{L}_j&0\\
0&\mathcal{L}_j
\end{pmatrix}
+O(\lambda^4),
\qquad j\in\{\mathrm{HH},\mathrm{U}\}.
\end{equation}
Here, \(\mathcal{L}_j\) represents the detector excitation probability and is determined by the derivative Wightman function,
\begin{equation}
\mathcal{L}_j=\lambda^2\int_{-\infty}^{\infty}dt
\int_{-\infty}^{\infty}dt'\,
\chi(t)\chi(t')e^{-i\omega(t-t')}
\mathcal W_j(t,t').
\end{equation}

We directly calculate the difference, \(\Delta \mathcal{L}=\mathcal{L}_{HH}-\mathcal{L}_U\). This approach eliminates the common vacuum contribution and avoids unnecessary numerical subtraction. Using the Gaussian Fourier transform $\widetilde{\chi}(k)=\sqrt{2\pi}\sigma
e^{-\sigma^2k^2/2}$, we obtain
\begin{equation}\label{LL}
\Delta \mathcal{L}=
\frac{\lambda^2\sigma^2}{2}
\int_0^\infty d\nu\,\nu n_H(\nu)
\left[
e^{-\sigma^2(\omega+\nu)^2}
+
e^{-\sigma^2(\omega-\nu)^2}
\right].
\end{equation}
Since the integrand is nonnegative, \(\Delta \mathcal{L}\geq0\), indicating that the Hartle–Hawking vacuum produces a larger excitation probability than the Unruh vacuum within the present model.
For equal prior probabilities, the optimal discrimination error is determined by the Helstrom bound \cite{QIB1,Helstrom},
\begin{equation}
P_{\mathrm{err}}^{\mathrm{SD}}
=\frac12-\frac14
\left\|\rho_D^{\mathrm{HH}}-\rho_D^{\mathrm{U}}\right\|_1,
\end{equation}
where \(\|X\|_1=\operatorname{Tr}\sqrt{X^\dagger X}\) denotes the trace norm.
Because the two reduced detector states are diagonal in the energy basis, their difference has eigenvalues \(\pm\Delta \mathcal{L}\). Consequently,
\begin{equation}\label{SD}
P_{\mathrm{err}}^{\mathrm{SD}}
=\frac12-\frac{\Delta \mathcal{L}}{2}
+O(\lambda^4).
\end{equation}
The optimal SD strategy is achieved by measuring in the energy basis, with the minimum error probability determined solely by the difference in local excitation probabilities at leading order.

\subsection{Two-Detector Global Helstrom Measurement
}\label{section32}

We now consider two spatially separated static detectors, A and B, coupled to a common quantum field, as illustrated in Fig. \ref{penrose}. The total interaction Hamiltonian takes the form 
\begin{equation}
\hat{H}_I(t)=\sum_{\mu=A,B}\lambda_\mu\chi(t)
\left(e^{i\omega_\mu t}\hat{\sigma}_\mu^+ +e^{-i\omega_\mu t}\hat{\sigma}_\mu^-\right)
\partial_t\hat{\phi}(t,r_\mu).
\end{equation}
Both detectors are initially prepared in \(|gg\rangle\), and the same Gaussian switching function is used for the two interactions.
Expanding the detector-field evolution to second order and tracing over the field degrees of freedom, the reduced detector state takes the X-shaped form \cite{PhysRevD.92.064042,tang2026,PhysRevD044001,TIAN2026140300}
\begin{equation}
\rho_{AB}^{(j)}=
\begin{pmatrix}
1-\mathcal{L}_{AA}^{j}-\mathcal{L}_{BB}^{j}&0&0&\mathcal{M}_j^*\\
0&\mathcal{L}_{BB}^{j}&\mathcal{L}_{AB}^{j*}&0\\
0&\mathcal{L}_{AB}^{j}&\mathcal{L}_{AA}^{j}&0\\
\mathcal{M}_j&0&0&0
\end{pmatrix}
+O(\lambda^4),
\end{equation}
in the basis \(\{|gg\rangle,|ge\rangle,|eg\rangle,|ee\rangle\}\).
The local coefficients \(\mathcal{L}_{AA}^j\) and \(\mathcal{L}_{BB}^j\) denote the excitation probabilities of detectors A and B, respectively. The coefficients \(\mathcal{L}_{AB}^j\) and \(\mathcal{M}_j\) characterize the coherence between the single excitation states and that between the joint ground and doubly excited states, respectively. Both coefficients depend on the field correlations between the two detector worldlines. 

To evaluate the difference between the two vacuum dependent output states, we define
\begin{equation}
a=\Delta \mathcal{L}_{AA},\quad
b=\Delta \mathcal{L}_{BB},\quad
c=\Delta \mathcal{L}_{AB},\quad
m=\Delta \mathcal{M}, \quad s=a+b,
\end{equation}
where \(\Delta X=X_{\mathrm{HH}}-X_{\mathrm{U}}\). Using the derivative Wightman function difference derived in Sec. II, the local response differences \(a\) and \(b\) are obtained through Gaussian Fourier integration. The coherence differences \(c\) and \(m\) are evaluated explicitly in Appendix \ref{A}, where the calculation of \(m\) additionally involves the time-ordered second order Dyson contribution. The resulting one-dimensional frequency integrals provide the coefficients entering the difference matrix.
 These expressions depend on the Hawking thermal occupation number, the redshifted detector frequencies, the switching width, and the tortoise coordinate separation.
The difference between the two reduced detector states becomes
\begin{equation}
\Delta\rho_{AB}=
\begin{pmatrix}
-s&0&0&m^*\\
0&b&c^*&0\\
0&c&a&0\\
m&0&0&0
\end{pmatrix}
+O(\lambda^4).
\end{equation}
The difference matrix decomposes into two independent blocks associated with the ground to double excitation and single excitation subspaces, allowing their respective contributions to the Helstrom trace norm to be evaluated separately.
As demonstrated in Appendix \ref{B}, the single excitation response difference block is positive semidefinite, which implies \(a,b\geq0\) and \(|c|^2\leq ab\). It follows that 
\begin{equation}
\left\|\Delta\rho_{AB}\right\|_1
=
s+\sqrt{s^2+4|m|^2}
+O(\lambda^4).
\end{equation}
The minimum discrimination error for an unrestricted joint measurement is 
\begin{equation}
P_{\mathrm{err}}^{\mathrm{TDG}}
=
\frac12-
\frac{
s+\sqrt{s^2+4|m|^2}
}{4}
+O(\lambda^4).
\end{equation}

\subsection{Coherence-assisted discrimination gain
}\label{section33}

To identify the operational contribution of the nonlocal detector coherences, we compare the unrestricted joint measurement with a measurement performed in the joint detector energy basis.
The latter accesses only the populations of the reduced detector states, giving
\begin{equation}\label{SD1}
P_{\mathrm{err}}^{\mathrm{TDL}}
=
\frac12-\frac{s}{2}
+O(\lambda^4).
\end{equation}
This strategy provides a population-based benchmark rather than an optimization over all possible local measurements.
The additional advantage of the global measurement over local energy-basis measurements is quantified by the coherence-assisted discrimination gain,
\begin{equation}
G_{\mathrm{coh}}=
P_{\mathrm{err}}^{\mathrm{TDL}}
-P_{\mathrm{err}}^{\mathrm{TDG}}
=
\frac{
\sqrt{s^2+4|m|^2}-s
}{4}+O(\lambda^4).
\end{equation}
This gain is nonnegative and vanishes when $m=0$.
The coherence-assisted gain is jointly determined by the total local response difference and the magnitude of the coherence difference. 
At leading perturbative order, its partial derivatives satisfy
\begin{equation}
\begin{aligned}
\left.
\frac{\partial G_{\mathrm{coh}}}{\partial |m|}
\right|_{s}
&=
\frac{|m|}{\sqrt{s^2+4|m|^2}}
\geq 0,\\
\left.
\frac{\partial G_{\mathrm{coh}}}{\partial s}
\right|_{|m|}
&=
\frac{1}{4}
\left(
\frac{s}{\sqrt{s^2+4|m|^2}}-1
\right)
\leq 0.
\end{aligned}
\label{eq:gain_derivatives}
\end{equation}
Thus, for a fixed local response difference, a larger coherence difference enhances the coherence-assisted gain, whereas for a fixed coherence difference, a larger local response difference reduces the additional gain. 
As shown in Appendix \ref{B}, the coherence difference satisfies $|m|^2\leq ab\leq s^2/4$. The upper bound at leading perturbative order:
\begin{equation}
0\leq G_{\mathrm{coh}}\leq\frac{\sqrt{2}-1}{4}s.
\end{equation}
For $s>0$, this bound implies that the discrimination advantage of TDG over the random-guessing limit can exceed that of TDL by at most $(\sqrt{2}-1)/2\simeq20.71\%$ at the same perturbative order.

\section{DISCRIMINATION ADVANTAGE AND ITS PARAMETER DEPENDENCE}\label{section4}

\begin{figure}[htbp]
\centering
\includegraphics[width=\textwidth]{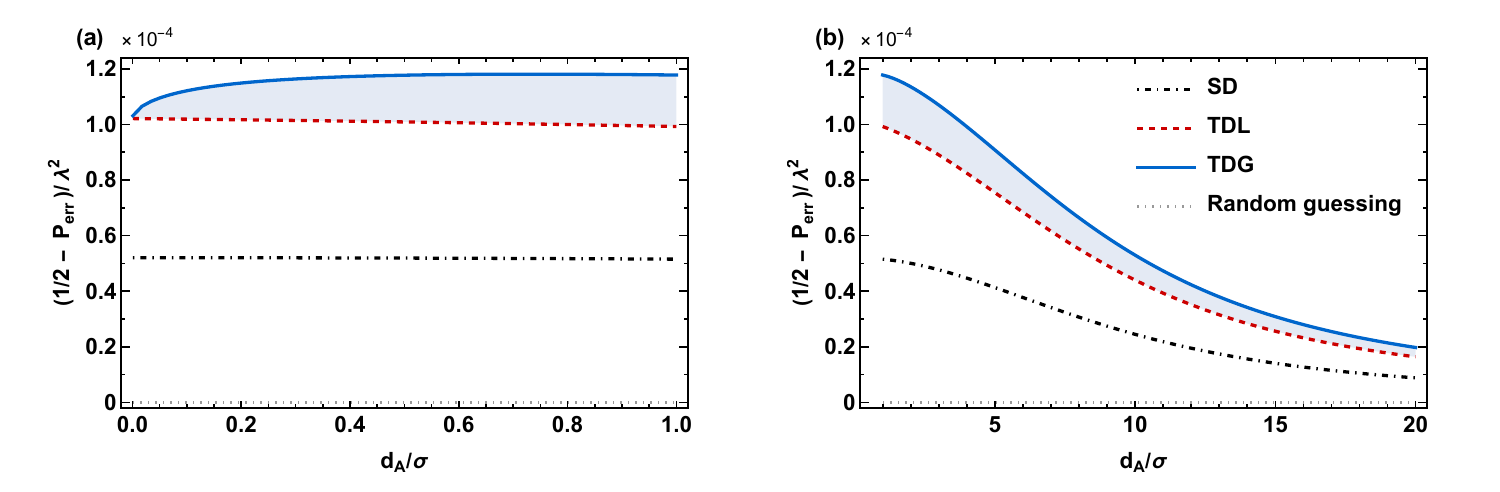}
\caption{Normalized discrimination advantage $(1/2-P_{\mathrm{err}})/\lambda^2$ for discriminating the Hartle--Hawking and Unruh vacua as a function of the dimensionless proper radial distance $d_A/\sigma$ from detector A to the event horizon in (a) the near-horizon region and (b) the region farther from the horizon. The black dash-dotted, red dashed, and blue solid curves correspond to the SD, TDL, and TDG strategies, respectively. The gray dotted line denotes random guessing, and the shaded region indicates the normalized coherence-assisted gain $G_{\mathrm{coh}}/\lambda^2$. The parameters are $d_{AB}/\sigma=2$, $M/\sigma=5$, $\Omega_A\sigma=\Omega_B\sigma=2$, and $\lambda_A=\lambda_B=\lambda=0.05$.}
\label{figTD1}
\end{figure}

In this section, we numerically compare the three discrimination strategies introduced in Sec. III (SD, TDL, and TDG) and examine the effects of the detector configuration and energy gaps on vacuum discrimination. To factor out the leading quadratic dependence on the coupling strength, we present the normalized discrimination advantage $(1/2-P_{\rm err})/\lambda^2$ and the normalized coherence-assisted gain $G_{\rm coh}/\lambda^2$. 
Fig. \ref{figTD1} shows the normalized discrimination advantages as functions of the dimensionless proper radial distance $d_A/\sigma$ from detector A to the event horizon, with the detector separation fixed at $d_{AB}/\sigma=2$. As predicted by the analytical results in Sec. III, the advantage of TDL over SD arises from the additional local response difference $b=\Delta \mathcal{L}_{BB}$, whereas the further improvement achieved by TDG is due to the coherence difference $m=\Delta \mathcal{M}$ between the ground and doubly excited states. The vertical separation between the TDL and TDG curves, indicated by the shaded region, gives the normalized coherence-assisted gain $G_{\rm coh}/\lambda^2$.
For the chosen parameters, the SD and TDL advantages vary only slightly near the horizon, while the TDG advantage increases and tends to level off (Fig. \ref{figTD1}(a)). At larger radial distances, all three discrimination advantages decrease (Fig. \ref{figTD1}(b)). Although these radial trends depend on the detector and interaction parameters, the ordering of the three strategies is preserved. The coherence-assisted gain remains positive at the radial positions considered.

\begin{figure}[htbp]
\centering
    \includegraphics[
        width=\linewidth,
    ]{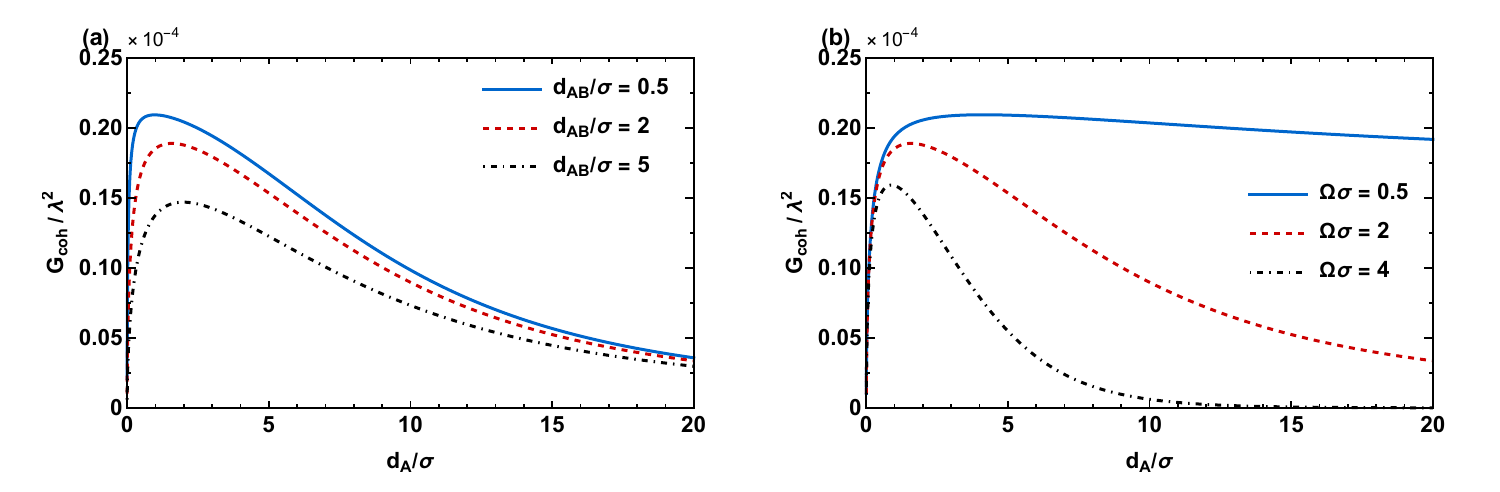}
\caption{Normalized coherence-assisted gain ($G_{\mathrm{coh}}/\lambda^2$) as a function of the dimensionless proper radial distance $d_A/\sigma$ from detector A to the event horizon for (a) different detector separations $d_{AB}/\sigma=0.5,\,2,\,5$ with $\Omega\sigma=2$, and (b) different detector energy gaps $\Omega\sigma=0.5,\,2,\,4$ with $d_{AB}/\sigma=2$. The remaining parameters are fixed at $M/\sigma=5$ and $\lambda_A=\lambda_B=\lambda=0.05$, with $\Omega_A=\Omega_B=\Omega$ in both panels.}
\label{v3}
\end{figure}

Figure \ref{v3} shows the radial dependence of the normalized coherence-assisted gain for different detector separations and energy gaps. For a fixed energy gap (Fig. \(\ref{v3}a\)), the gain exhibits a nonmonotonic radial dependence, increasing rapidly near the horizon before reaching a maximum and subsequently decreasing.
A smaller detector separation yields a larger coherence-assisted gain throughout the investigated radial range.
The reduction in gain is partly associated with the spatial phase factors $e^{\pm i\nu(r_{*A}-r_{*B})}$ entering $m$, which can suppress the nonlocal coherence difference through oscillatory cancellation at larger separations.
Increasing the detector separation also shifts the peak of the coherence-assisted gain toward larger radial distances.
Fig. \ref{v3}(b) shows that smaller detector energy gaps yield larger coherence-assisted gains over a broader radial range.
For larger energy gaps, the gain decreases more rapidly beyond its maximum.
This behavior is partly attributed to the Gaussian factor $\exp[-\sigma^2(\omega_A+\omega_B)^2/4]$ entering $m$, which suppresses the coherence difference at larger redshifted detector frequencies. In contrast to increasing the detector separation, increasing the energy gap shifts the peak of the coherence-assisted gain toward the horizon.

\section{Conclusion}\label{section42}

In this work, we investigated the operational discrimination of the Hartle–Hawking and Unruh vacua using two spatially separated static Unruh–DeWitt detectors derivatively coupled to a massless scalar field in $(1+1)$-dimensional Schwarzschild spacetime. By expressing the reduced detector state difference in terms of the difference in the derivative Wightman functions, we obtained analytical expressions for the error probabilities of the SD, TDL, and TDG strategies to leading order in the detector–field coupling strengths.

The two types of coherence differences in the joint detector state play distinct roles in vacuum discrimination. At leading order, the additional discrimination advantage of TDG over TDL arises from the coherence difference between the joint ground and doubly excited states. In contrast, the single excitation coherence difference does not enter the Helstrom trace norm explicitly owing to the positive semidefiniteness of the corresponding response difference block. The resulting coherence-assisted gain depends on both the total local response difference and the magnitude of the ground to double excitation coherence difference. The nonnegative thermal spectral weight further imposes an analytical upper bound on this gain in terms of the local response differences.
Our numerical results show that the coherence-assisted gain exhibits a nonmonotonic radial dependence, reaching a maximum at a finite proper distance from the event horizon and remaining nonzero beyond the near horizon region. Within the investigated parameter ranges, reducing either the proper separation between the detectors or their energy gaps enhances this gain, while smaller energy gaps also extend the radial region over which it remains appreciable.

For the weak-coupling parameters considered here, the absolute single shot discrimination advantages remain small, with the error probabilities of all three strategies close to the random-guessing limit. Nevertheless, our results establish a quantitative relation between vacuum induced differences in detector state coherences and operational vacuum distinguishability in curved spacetime. Future work could focus on optimizing detector configurations and measurement strategies, exploring repeated probing protocols, and accounting for higher-order corrections to the detector dynamics. An extension to $(3+1)$-dimensional black hole spacetimes would clarify the roles of mode scattering and angular degrees of freedom in vacuum discrimination.

\begin{acknowledgments}
This work is supported by the National Natural Science Foundation of China (Grants No. 12505084, No. 12475051, and No. 12374408); the science and technology innovation
Program of Hunan Province under grant No. 2024RC1050; the Natural Science Foundation of Hunan Province under Grant No. 2025JJ60019.
\end{acknowledgments}

\begin{appendix}
\section{EVALUATION OF THE TWO-DETECTOR COHERENCE DIFFERENCES}\label{A}
In this appendix, we derive the one-dimensional frequency integrals for the coherence differences $c=\Delta \mathcal{L}_{AB}$ and $m=\Delta \mathcal{M}$ entering the two-detector state difference $\Delta\rho_{AB}$. We use the Gaussian switching function $\chi(t)=\exp[-t^2/(2\sigma^2)]$ and the thermal spectral weight $h(\nu)=\nu n_H(\nu)$.
Using the derivative Wightman function difference derived in Sec. II, we write
\begin{equation}
\Delta\mathcal{W}_{AB}(t,t')
=D(t-t'+\Delta r_*),
\end{equation}
where $\Delta r_*=r_{*A}-r_{*B}$ is the tortoise coordinate difference between the two detectors.
With the convention \(c=\Delta \mathcal{L}_{AB}\), the cross response coefficient is \cite{2020Harvesting,PhysRevD.92.064042,PhysRevD.104.125005}
\begin{equation}\label{A2}
\begin{aligned}
c={}&\lambda_A\lambda_B
\int_{-\infty}^{\infty}dt
\int_{-\infty}^{\infty}dt'\,
\chi(t)\chi(t')\times e^{i(\omega_A t-\omega_Bt')}
\Delta\mathcal W_{AB}(t,t').
\end{aligned}
\end{equation}
Substituting the spectral representation of \(D(z)\) into Eq. (\ref{A2}) and using the Fourier transform of the Gaussian switching function, we obtain 
\begin{equation}
\begin{aligned}\label{A3}
c={}&\frac{\lambda_A\lambda_B\sigma^2}{2}
\int_0^\infty d\nu\,h(\nu)
\Big[
e^{i\nu \Delta r_*}
e^{-\frac{\sigma^2}{2}
[(\omega_A+\nu)^2+(\omega_B+\nu)^2]}+
e^{-i\nu \Delta r_*}
e^{-\frac{\sigma^2}{2}
[(\omega_A-\nu)^2+(\omega_B-\nu)^2]}
\Big].
\end{aligned}
\end{equation}
Unlike the local response differences, $c$ contains the spatial phase factors $e^{\pm i\nu\Delta r_*}$, which encode the tortoise coordinate difference between the detectors.

The ground to double excitation coherence difference \(m=\mathcal{M}_{\mathrm{HH}}-\mathcal{M}_{\mathrm U}\) arises from the time-ordered second order Dyson contribution. It can be written as
\begin{equation}\label{A4}
\begin{aligned}
m={}&-\lambda_A\lambda_B
\int_{-\infty}^{\infty}dt
\int_{-\infty}^{t}dt'\,
\chi(t)\chi(t')\\
&\times\Big[
e^{i(\omega_A t+\omega_Bt')}
\Delta\mathcal W_{AB}(t,t')+
e^{i(\omega_Bt+\omega_At')}
\Delta\mathcal W_{BA}(t,t')
\Big].
\end{aligned}
\end{equation}
For Gaussian switching,
\begin{equation}
\chi(t)\chi(t')
=
e^{-(\frac{t+t'}2)^2/\sigma^2-(t-t')^2/(4\sigma^2)}.
\end{equation}
Defining \(\Sigma=\omega_A+\omega_B\) and \(q=(\omega_A-\omega_B)/2\), the center time integration gives
\begin{equation}
\int_{-\infty}^{\infty}d(\frac{t+t'}2)\,
e^{-(\frac{t+t'}2)^2/\sigma^2+i\Sigma (\frac{t+t'}2)}
=
\sqrt{\pi}\sigma
e^{-\sigma^2\Sigma^2/4}.
\end{equation}
Using \(\Delta\mathcal W_{AB}(t,t')=D(t-t'+\Delta r_*)\) and \(\Delta\mathcal W_{BA}(t,t')=D(t-t'-\Delta r_*)\), we obtain
\begin{equation}
\begin{aligned}
m={}&-\lambda_A\lambda_B\sqrt{\pi}\sigma
e^{-\sigma^2\Sigma^2/4}\\
&\times\int_0^\infty d(t-t')\,
e^{-(t-t')^2/(4\sigma^2)}
\left[
e^{iq(t-t')}D(t-t'+\Delta r_*)
+e^{-iq(t-t')}D(t-t'-\Delta r_*)
\right].
\end{aligned}
\end{equation}
Since the vacuum difference kernel is real and even, \(D(-z)=D(z)\), the second term can be transformed by \(\delta t\mapsto-\delta t\). The two time-ordered contributions therefore combine into a full-line integral,
\begin{equation}
\begin{aligned}
m={}&-\lambda_A\lambda_B\sqrt{\pi}\sigma
e^{-\sigma^2\Sigma^2/4}\\
&\times\int_{-\infty}^{\infty}d(t-t')\,
e^{-(t-t')^2/(4\sigma^2)+iq(t-t')}D(t-t'+\Delta r_*).
\end{aligned}
\end{equation}
Finally, substituting
\begin{equation}\label{A10}
D(z)=\frac1{2\pi}
\int_0^\infty d\nu\,h(\nu)\cos(\nu z),
\end{equation}
and evaluating the remaining Gaussian Fourier integral gives
\begin{equation}
\begin{aligned}\label{A11}
m={}&-\frac{\lambda_A\lambda_B\sigma^2}{2}
\int_0^\infty d\nu\,h(\nu)
\Big[
e^{i\nu \Delta r_*}
e^{-\frac{\sigma^2}{2}
[(\omega_A+\nu)^2+(\omega_B-\nu)^2]}\\
&\qquad\qquad+
e^{-i\nu \Delta r_*}
e^{-\frac{\sigma^2}{2}
[(\omega_A-\nu)^2+(\omega_B+\nu)^2]}
\Big].
\end{aligned}
\end{equation}
Equations (\ref{A3}) and (\ref{A11}), together with Eq. (\ref{LL}), provide the frequency integrals required to construct $\Delta\rho_{AB}$.
The reduction of the time-ordered terms to a line integral relies on the real and even structure of the HH–U difference kernel. This simplification should not be assumed for the individual vacuum Wightman functions.

\section{TRACE NORM OF THE TWO-DETECTOR STATE DIFFERENCE }\label{B}

In this appendix, we derive the trace norm of the two-detector state difference used in the Helstrom bound in Sec. III by establishing the positive semidefiniteness of the single excitation block.
In the ordered basis $\{|gg\rangle,|ge\rangle,|eg\rangle,|ee\rangle\}$, the detector state difference is given by $\Delta\rho_{AB}=X+\mathcal{O}(\lambda^4)$, where
\begin{equation}
X=
\begin{pmatrix}
-s&0&0&m^*\\
0&b&c^*&0\\
0&c&a&0\\
m&0&0&0
\end{pmatrix},
\qquad s=a+b.
\end{equation}
By reordering the basis states, $X$ decomposes into two independent blocks associated with the subspaces $\{|gg\rangle,|ee\rangle\}$ and $\{|ge\rangle,|eg\rangle\}$:
\begin{equation}
X_0=
\begin{pmatrix}
-s&m^*\\
m&0
\end{pmatrix},
\qquad
X_1=
\begin{pmatrix}
b&c^*\\
c&a
\end{pmatrix}.
\end{equation}
Their eigenvalues are
\begin{equation}
\xi_\pm^{(0)}
=
\frac{-s\pm\sqrt{s^2+4|m|^2}}{2},
\end{equation}
and
\begin{equation}
\xi_\pm^{(1)}
=
\frac{s\pm\sqrt{(a-b)^2+4|c|^2}}{2}.
\end{equation}

To determine the signs of $\xi_\pm^{(1)}$, we use the spectral representation of the HH--U derivative Wightman function difference, for which the thermal spectral weight $h(\nu)=\nu n_H(\nu)$ is nonnegative. For each detector $\mu\in\ \{A,B\}$, we define the spectral amplitudes
\begin{equation}
\begin{aligned}
F_\mu^{(\pm)}(\nu)
={}&
\frac{\lambda_\mu\sigma}{\sqrt{2}}
\sqrt{h(\nu)}
e^{-\frac{\sigma^2}{2}(\omega_\mu\pm\nu)^2}
e^{\pm i\nu r_*(r_\mu)}.
\end{aligned}
\end{equation}
The local response and coherence differences can be expressed in terms of these spectral amplitudes as
\begin{equation}
\begin{aligned}
a&=\int_0^\infty d\nu\sum_{\epsilon=\pm1}
|F_A^{(\epsilon)}(\nu)|^2,\\
b&=\int_0^\infty d\nu\sum_{\epsilon=\pm1}
|F_B^{(\epsilon)}(\nu)|^2,\\
c&=\int_0^\infty d\nu\sum_{\epsilon=\pm1}
F_A^{(\epsilon)}(\nu)F_B^{(\epsilon)*}(\nu),\\
m&=-\int_0^\infty d\nu\sum_{\epsilon=\pm1}
F_A^{(\epsilon)}(\nu)F_B^{(-\epsilon)}(\nu).
\end{aligned}
\label{eq:spectral_amplitudes}
\end{equation}
Applying the Cauchy--Schwarz inequality and noting that the sum over $\epsilon=\pm1$ is invariant under $\epsilon\to-\epsilon$, we obtain
\begin{equation}
|c|^2\leq ab,\qquad |m|^2\leq ab.
\end{equation}
The first inequality ensures the positive semidefiniteness of the single-excitation block, while the second constrains the magnitude of the coherence difference $m$.
Since $a,b\geq0$, we have
\begin{equation}
\sqrt{(a-b)^2+4|c|^2}\leq a+b.
\end{equation}
Both eigenvalues of $X_1$ are therefore nonnegative, and its trace norm reduces to
\begin{equation}
\|X_1\|_1
=\xi_+^{(1)}+\xi_-^{(1)}
=s.
\end{equation}

For $X_0$, the eigenvalues satisfy $\xi_+^{(0)}\geq0$ and $\xi_-^{(0)}\leq0$, yielding
\begin{equation}
\|X_0\|_1
=
\xi_+^{(0)}-\xi_-^{(0)}
=
\sqrt{s^2+4|m|^2}.
\end{equation}
Combining the two blocks, we obtain
\begin{equation}
\|\Delta\rho_{AB}\|_1
=
s+\sqrt{s^2+4|m|^2}
+\mathcal{O}(\lambda^4),
\end{equation}
which gives the leading order trace norm entering the Helstrom bound in Sec. III.

The positive semidefiniteness of $X_1$ explains why $c$ does not appear explicitly in the trace norm. At leading order, $m$ is therefore the only coherence difference contributing to the additional discrimination advantage of the global measurement over the local energy basis measurement.
\end{appendix}

\bibliographystyle{unsrt}
\bibliography{reference}
\end{document}